%% file: main.tex
\documentclass{article}
\usepackage{spconf,amsmath,graphicx,hyperref}
\usepackage{cite}
\usepackage{adjustbox}
\usepackage{booktabs}
\usepackage{multirow}

\title{Gvoice-Turn: Unified Streaming ASR and Word-Level Turn Detection with Interleaved Audio-Text LLMs}
\name{Hang Shao, Jingyong Hou, Yuanbo Fang, Fei Jiang, Dong Yang}
\address{Gvoice, Tencent}
\begin{document}
\nocite{IEEEexample:BSTcontrol} 
\ninept

\maketitle
\begin{abstract}
Recent advances in spoken large language model (SLLM)-based full-duplex dialogue systems have enabled increasingly natural real-time interactions. However, accurate turn state prediction under streaming constraints remains a fundamental challenge, as the system must reliably distinguish interruptions, backchannels, and turn completion with limited context and low latency.
Existing approaches typically rely on pipeline architectures, where voice activity detection (VAD), automatic speech recognition (ASR), and turn prediction are performed by separate modules. Such designs not only introduce additional latency but also prevent effective integration of semantic information from ASR into turn decision making, leading to suboptimal performance in streaming scenarios.
In this work, we propose Gvoice-Turn, a unified streaming framework that jointly models ASR and turn state prediction within a single LLM-based architecture. Our model generates transcriptions while simultaneously predicting word-level turn state labels, enabling fine-grained and low-latency turn detection. Notably, the proposed model is lightweight (0.6B parameters) while maintaining strong performance.
To support evaluation in realistic streaming settings, we construct a word-level streaming turn detection benchmark, which captures long-form conversational dynamics. Furthermore, we introduce a delayed decision mechanism with retrospective refinement, allowing the model to revise recent predictions using limited future context, thereby improving turn state accuracy with minimal additional latency.
\end{abstract}
\begin{keywords}
Streaming Turn Detection, Streaming Automatic Speech Recognition, Spoken Large Language Models.
\end{keywords}
\section{Introduction}
\label{sec:intro}
\input{sections/introduction}

\section{Related Work}
\label{sec:related_work}
\input{sections/related_work}

\section{Method}
\label{sec:method}
\input{sections/method}

\section{Experiment}
\label{sec:experiment}
\input{sections/expriment}

\vspace{-1em}
\section{Conclusion}
\label{sec:conclusion}
\input{sections/conclusion}







\bibliographystyle{IEEEtran}
\bibliography{strings,refs}
\newpage

\end{document}

%% file: sections/introduction.tex



In recent years, spoken dialogue systems~\cite{yu2024salmonn,Lamp86,gao2025lucy,long2025vita,zhang2025omniflatten} have been gradually evolving from traditional half-duplex interaction to full-duplex interaction. In half-duplex settings, conversations proceed in a turn-by-turn manner, where the system cannot listen and speak simultaneously, resulting in less natural interactions. In contrast, full-duplex dialogue models are capable of listening while speaking, which more closely aligns with human communication. However, full-duplex systems must handle a range of complex scenarios, including user interruptions, filtering out non-informative backchannels, and responding to user pause or stop commands. Therefore, real-time dynamic turn-taking is a crucial component for enabling effective full-duplex interaction.

Existing approaches to full-duplex dialogue can be broadly categorized into two paradigms. The first adopts an end-to-end formulation, where full-duplex capability is integrated directly into a single dialogue model that jointly models both user and system speech streams~\cite{defossez2024moshi,veluri2024beyond,nguyen2023generative,team2025fun,roy2026personaplex}. These methods typically rely on full-duplex conversational data to enable continuous interaction, without explicitly modeling turn states, although some variants introduce dedicated turn state tokens to improve controllability~\cite{fu2024vita,chen2025minmo,ma2025language,wang2024freeze}. Despite their unified design, such approaches suffer from a fundamental limitation: the tight coupling between interaction control and content generation makes it difficult to disentangle decision-making from response generation, thereby restricting both controllability and interpretability. In addition, the scarcity of large-scale full-duplex conversational data poses a significant challenge to their generalization and scalability.

The second approach follows a modular full-duplex paradigm, where an external turn state prediction module is combined with a half-duplex dialogue model to enable full-duplex interaction~\cite{ten_turn,li2026easy,wang2026fastturn,chen2025fireredchat,wu2025phoenix}. A typical pipeline adopts a VAD-ASR-Turn Detection framework, where long speech is first segmented using voice activity detection, then transcribed into text by an ASR model, and finally processed by a text-based turn detection module to determine whether the dialogue model should respond. However, traditional VAD methods primarily rely on acoustic information and lack semantic understanding, which can lead to inaccurate segmentation. Combined with subsequent ASR and text-based turn detection modules, this cascaded design introduces additional latency and leads to error accumulation across stages. 
Although there have been some attempts at semantic-based VAD~\cite{wu2025phoenix}, these methods do not explicitly leverage semantic representations as input, and the role of ASR-derived semantic information in turn detection remains insufficiently explored.

Therefore, we propose Gvoice-Turn, a unified framework that jointly models LLM-based ASR architectures and turn-state prediction. We simulate streaming input using a multi-turn conversational formatting scheme, and introduce an audio–text interleaved input representation to enable unified modeling of speech and text within a single LLM backbone. This results in an LLM-based ASR system that achieves strong performance on standard streaming ASR benchmarks.
On top of the LLM decoding head, we further introduce a dedicated state prediction head for turn-state classification. Moreover, existing turn detection benchmarks are predominantly formulated as utterance-level classification tasks, which fail to accurately reflect performance under realistic streaming conditions. To address this limitation, we construct a new streaming-oriented word-level turn detection benchmark.
Finally, we propose a delayed decision strategy with retrospective state refinement, allowing the model to revise previously predicted states based on newly observed context, thereby further improving turn-state labeling accuracy.

In summary, our main contributions are as follows:
\begin{enumerate}
\item We propose Gvoice-Turn, which formulates streaming LLM-based ASR as a multi-turn conversational problem and jointly models it with turn-state prediction. It achieves strong performance on utterance-level benchmarks such as Easy-Turn.
\item To better evaluate turn detection in realistic streaming settings, we construct Gvoice-Turn-Test, a streaming turn-state prediction benchmark that enables more accurate evaluation of word-level state labels under real streaming conditions. The proposed model also achieves strong performance on this benchmark.
\item We introduce a delayed decision mechanism with revisable historical states for streaming scenarios, where semantic boundary decisions may depend on future context. This approach further improves the accuracy of turn-state prediction.
\end{enumerate}

%% file: sections/related_work.tex
\subsection{Streaming LLM-based ASR}
Recent studies~\cite{Qwen3-ASR,xu2025qwen3,team2026qwen3,an2025funaudio} predominantly adopt an architecture that couples an audio encoder, an adapter, and a large language model. In this paradigm, the audio encoder extracts acoustic representations, while the adapter projects these features into the LLM embedding space, enabling unified modeling by concatenating audio and text embeddings as inputs to the LLM backbone.

Conventional approaches, such as Connectionist Temporal Classification (CTC)~\cite{graves2012connectionist} and Recurrent Neural Network Transducer (RNNT)~\cite{graves2012sequence}, are inherently well-suited for streaming ASR due to their monotonic alignment properties. Building upon these foundations, recent efforts to integrate LLMs into streaming ASR~\cite{jia2025efficient,seide2024speech,wan2026streaming,xia2026uni} have substantially advanced the capability of LLM-based streaming systems. Representative studies in this direction include Transducer-Llama~\cite{deng2025transducer}, which integrates a large language model into a factorized transducer framework as a non-blank prediction module for contextual enhancement. SpeechLLM-XL~\cite{jia2025efficient} and Speech ReaLLM~\cite{seide2024speech} explore streaming-capable training strategies by segmenting speech and text into structured sequences. In addition, MoChA-ASR~\cite{wan2026streaming} adopts monotonic chunk-wise attention combined with a read–write policy network and a MinLT optimization objective to reduce latency in streaming recognition. More recently, Uni-ASR~\cite{xia2026uni} introduces a unified LLM-based architecture that supports both streaming and non-streaming inference within a single model design.
\subsection{Streaming Turn Detection}
Full-duplex dialogue systems require robust handling of interruptions and rejection, thereby necessitating accurate modeling of user turn states~\cite{lu2026survey}. Traditional pipelines, such as Ten-Turn~\cite{ten_turn}, first segment speech into short utterances using VAD, then transcribe them with an ASR model, and finally perform turn-level prediction on the resulting text.
Recent approaches, including EasyTurn~\cite{li2026easy} and FastTurn~\cite{wang2026fastturn}, integrate ASR and text-level turn detection into a unified process, eliminating the need for a cascaded ASR–classification pipeline. However, they still rely on VAD for segmentation and operate on offline utterance-level inputs.
To enable real-time turn-state prediction, streaming turn detection methods have been proposed. For instance, SoulX-Duplex~\cite{yan2026soulx} and X2-Turn~\cite{fu2026x2} perform chunk-level turn-state inference under streaming conditions. In addition, Next-Turn~\cite{tsoi2026next} predicts dialogue turns by modeling the temporal interval between the current time step and the onset of the next utterance.

%% file: sections/method.tex
\begin{figure*}[t]
    \vspace{-1em}
    \centering
    \includegraphics[width=0.9\textwidth]{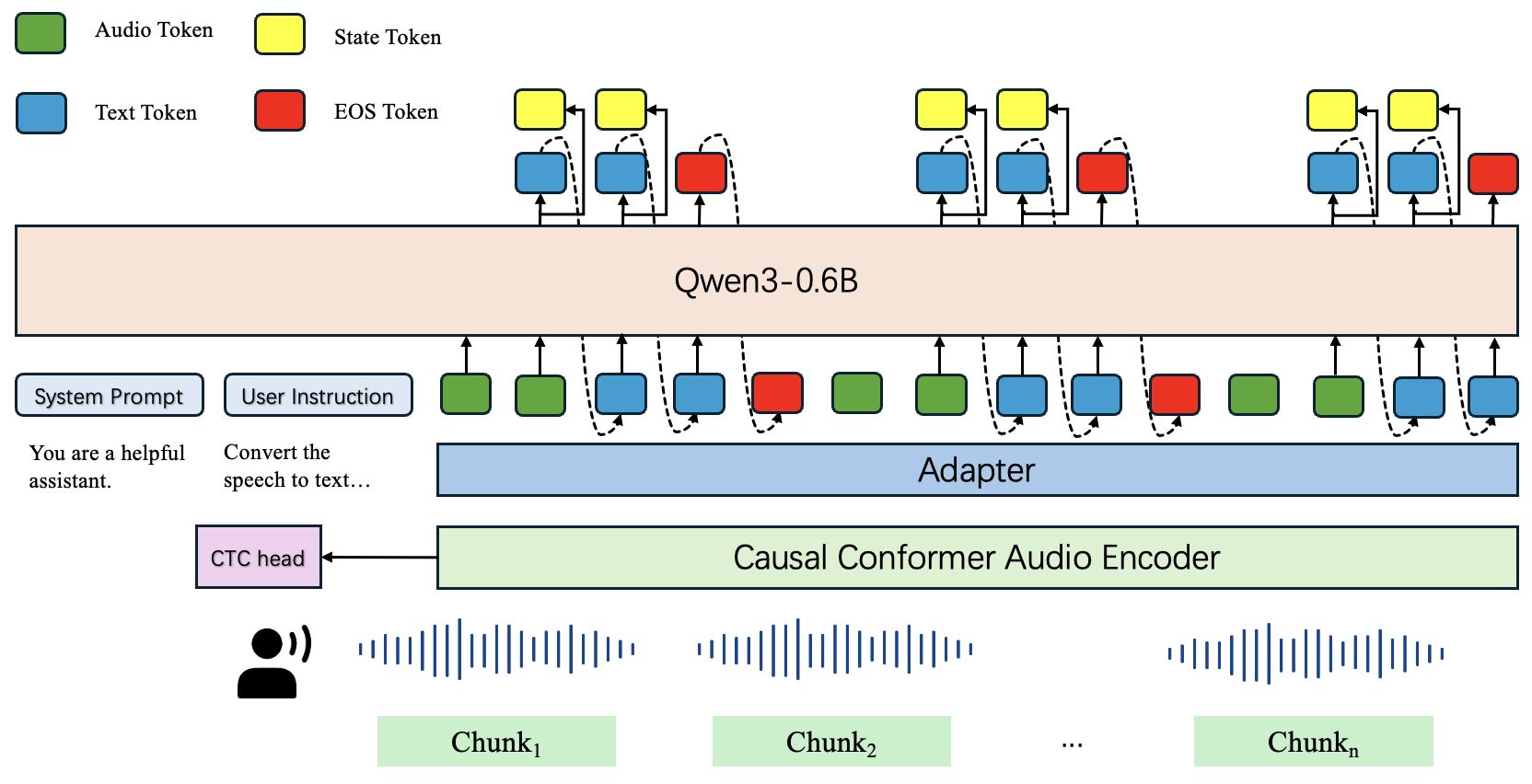}
    \caption{Overview of the Gvoice-Turn framework. It supports chunk-level streaming input (e.g., 320 ms) and jointly models streaming ASR and state prediction in a unified architecture. Audio frames are downsampled to 12.5 Hz and, together with text tokens, are fed into the backbone LLM in an interleaved manner.}
    \vspace{-0.5em}
    \label{fig:model_arch}
    \vspace{-15pt}
\end{figure*}

The overall architecture of Gvoice-Turn is illustrated in Fig.~\ref{fig:model_arch}. In the following sections, we mainly describe the definition of turn state labels, the modeling of audio-text tokens, the training pipeline, and the delayed decision strategies for streaming state prediction.
\subsection{Joint Streaming ASR and Turn State Prediction}

\subsubsection{Turn State Token Design}
We define five turn state labels to enable dynamic state transitions in full-duplex dialogue systems, as follows:
\begin{itemize}
    \item \textbf{Complete}: Indicates that the user's utterance is semantically complete and a system response can be generated.
    \item \textbf{Incomplete}: Indicates that the user's input is not yet semantically complete, and the system should continue listening for further speech.
    \item \textbf{Backchannel}: Indicates backchannel behaviors from the user, such as acknowledgments like “uh-huh” or “yeah”.
    \item \textbf{Wait}: Indicates that the user has intentionally paused the conversation.
    \item \textbf{Idle}: Indicates that the current audio chunk contains silence or background noise.
\end{itemize}

\subsubsection{Joint Streaming ASR and Turn State Prediction with Dual-Head Modeling}


To enable turn state prediction without degrading the autoregressive text generation capability of the LLM, we adopt a dual-head architecture, where separate heads are used to model ASR text tokens and turn state tokens, respectively.

The input audio features are first encoded by a causal streaming conformer encoder, which downsamples the original 100 Hz Mel-spectrogram to 12.5 Hz. The resulting audio tokens are then jointly modeled with text tokens generated autoregressively by the LLM backbone.
On the input side, we adopt an interleaved audio–text input format:
\begin{equation}
\begin{split}
\mathcal{L}_{\text{asr}}
= -\sum_{j=1}^L \log P(T_j \mid \text{Interleave}(A_{\leq i}, T_{<j}))
\end{split}
\label{eq:eq1}
\end{equation}

where \(A_i\) denotes audio tokens and \(T_j\) denotes text tokens. \(L\) is the total length of the output text token sequence. Note that the ratio between audio token index \(i\) and text token index \(j\) is not fixed and may vary across different chunks and utterances.

For turn state prediction, we leverage the text hidden state at the current decoding step to predict the corresponding turn state:

\begin{equation}
\mathcal{L}_{\text{turn}} = -\sum_{t=1}^L \log P(S_t \mid H_t)
\label{eq:eq2}
\end{equation}

where \(H_t\) denotes the hidden state of the \(t\)-th output token, and \(S_t\) represents the corresponding turn state label, L denotes the total length of the output token sequence.

Finally, the model is optimized using a joint training objective:

\begin{equation}
\mathcal{L}_{\text{model}} = \mathcal{L}_{\text{asr}} + \lambda \mathcal{L}_{\text{turn}}
\label{eq:eq3}
\end{equation}

where \(\lambda\) is a balancing coefficient that controls the trade-off between ASR performance and turn state prediction accuracy.

\subsection{Streaming Word-Level Turn State Prediction}
Existing open-source turn detection benchmarks are primarily utterance-level and focus on single-sentence evaluation. To assess turn detection performance under long-form streaming audio, we construct a word-level turn state prediction benchmark. Unlike CTC-based ASR systems, which naturally provide frame-level alignments, LLM-based ASR models do not produce explicit alignments. To enable streaming training and evaluation, we therefore employ the Montreal Forced Aligner (MFA)~\cite{mcauliffe2017montreal} to obtain word-level timestamps. For Chinese tokens, we remove one-to-many mappings in the tokenizer to enforce a strict one-to-one correspondence between tokens and characters. Based on the resulting word-level timestamps, we determine which characters correspond to each audio chunk, thereby recovering the transcript segment associated with each chunk in a streaming dialogue setting.

To construct word-level turn state labels, we further employ DeepSeek-V4-Flash to segment long utterances and assign one of three labels: complete, backchannel, or wait. For each segmented unit, only the final word is assigned the corresponding state label, while all preceding words are labeled as incomplete. Audio segments without valid MFA alignments are labeled as idle. In addition, we incorporate background noise, electronic sounds, and singing segments into the dataset, which are also labeled as idle.

\vspace{-1em}
\subsection{Delayed Decision with Retrospective State Revision}
In long-form streaming audio scenarios, certain turn states cannot be determined immediately, as they require future context for disambiguation. This is particularly common when the end of one utterance and the beginning of the next exhibit potential continuity, making boundary detection ambiguous.
To address this issue, we introduce a delayed decision strategy that revises recent historical turn states during streaming training and inference. Specifically, at the \(i\)-th decoding step, the state of a previous token at step \(j\) is updated as follows:
\begin{equation}
P_{S_j} = \text{Softmax}(\text{Linear}(H_j + H_i)), \quad (j < i)
\end{equation}

where \(H_i\) and \(H_j\) denote the hidden states of the text tokens at steps \(i\) and \(j\), respectively.

Turn state labels are no longer fixed; instead, they evolve dynamically under streaming input. We employ DeepSeek-V4-Flash to segment each semantic unit and, at each candidate boundary (e.g., the \(i\)-th token), estimate the minimum number of future tokens (denoted as \(k\)) required to confidently determine whether the segmentation is valid.
Accordingly, at a candidate boundary corresponding to the \(i\)-th token, the turn state is initially set to incomplete. Once the stream reaches the \((i + k)\)-th token, the previously assigned state at position \(i\) is revisited and updated to its final turn state label.

%% file: sections/expriment.tex
\vspace{-1em}
\subsection{Data and Model}
We use approximately 200k hours of in-house Chinese speech data, together with publicly available datasets such as Emilia, to train the first-stage modality alignment. Subsequently, we apply the MFA to obtain word-level timestamps, which are used to construct streaming ASR training data.
The audio encoder is a 24-layer causal Conformer with 8-head relative self-attention (512-dimensional output, 2048-dimensional feed-forward network, Swish activation) and a depthwise convolution module with a kernel size of 33. The input features are 80-dimensional log-Mel filterbanks extracted from 16 kHz audio using a 25 ms window and a 10 ms frame shift (i.e., 100 Hz frame rate), followed by ×8 downsampling via a convolutional front-end. Dynamic chunking and strict causal masking are employed to support streaming ASR.
The audio encoder contains approximately 160M parameters. Together with a two-layer MLP adapter and a Qwen3-0.6B LLM backbone, the overall model has approximately 800M parameters.

\vspace{-1em}
\subsection{Training Details}
The audio encoder is first pretrained with a CTC objective using a learning rate of 2e-4 for 50 epochs. It is then integrated with the LLM for subsequent alignment training.
The overall training procedure consists of two stages. In the first stage, large-scale offline ASR data is used to train the audio–text adapter for cross-modal representation alignment. In the second stage, we further leverage streaming ASR and turn detection data to jointly train the adapter and LLM backbone, enabling the model to perform both streaming ASR and word-level turn state prediction.

We optimize the model using the Adam optimizer with an initial learning rate of \(5 \times 10^{-4}\). A warmup learning rate scheduler is applied with 5,000 warmup steps, followed by a linear decay strategy. The model is trained for 3 epochs in total. To stabilize training under large-scale streaming sequences, we apply gradient clipping with a norm threshold of 1.0 and gradient accumulation over 2 steps to effectively increase the batch size.

\vspace{-1.5em}
\begin{table}[h]
    \centering
    \caption{Utterance-level Turn State Evaluation on Easy-Turn Testset}
    \begin{adjustbox}{width=0.5\textwidth}
    \begin{tabular}{l|c|c|c|c|c}
        \toprule
        Model & Streaming & $\text{ACC}_{comp}$ & $\text{ACC}_{incomp}$ & $\text{ACC}_{bc}$ & $\text{ACC}_{wait}$ \\
        \midrule
        Paraformer + Ten Turn~\cite{ten_turn} &  N & 86.67	& 89.30 &	- & 	- \\
        Smart Turn V3 & N	& 91.33	& 60.00 &	-	& - \\
        Easy-Turn~\cite{li2026easy} & N	& 96.33	 & 97.67 &	91	& - \\
        SoulX-Duplug~\cite{yan2026soulx} & Y & 89.33 & 79.33 &	- &	- \\
        X2-Turn~\cite{fu2026x2} & Y & 91 & 93 & 96 & - \\
        Gvoice-Turn(Ours) & Y & 97 & 98.33 & 91	& 96 \\
        \bottomrule
    \end{tabular}
    \end{adjustbox}
    \label{tab:offline_turn}
\end{table}
\vspace{-2.5em}
\subsection{Utterance-Level Turn State Evaluation}

For utterance-level turn state evaluation, we adopt the Easy-Turn benchmark. Table~\ref{tab:offline_turn} reports the performance of different models under both streaming and non-streaming settings.
Overall, our model achieves consistently strong performance across all turn state categories, including complete, incomplete, backchannel, and wait. In particular, Gvoice-Turn achieves the best or competitive results on most metrics, with notable improvements on incomplete and wait states, which are critical for real-time interaction modeling.
It is also worth noting that several baseline systems do not support the wait state, highlighting the advantage of our unified formulation for fine-grained turn state prediction.

\vspace{-1em}
\subsection{Streaming Word-Level Turn State Evaluation}
\label{sec:streaming_turn_eval}
\vspace{-2em}
\begin{table}[h]
    \centering
    \caption{Streaming word-level turn state evaluation. ACC denotes accuracy under the teacher-forcing setting, while WSER (Word-level State Error Rate) measures the discrepancy between autoregressively generated state predictions and ground-truth labels in realistic streaming scenarios. The symbol "*" indicates that both CTC-prefill and delayed decision strategies are applied.}
    \begin{adjustbox}{width=0.5\textwidth}
    \begin{tabular}{l|c|c|c|c|c}
        \toprule
        Model & $\text{ACC}_{comp}$ & $\text{ACC}_{incomp}$ & $\text{ACC}_{bc}$ & $\text{ACC}_{wait}$ & WSER \\
        \midrule
        SoulX-Duplug~\cite{yan2026soulx} & 60.22 & 89.24 & 82.35 & N/A & 14.63 \\
        X2-Turn~\cite{fu2026x2} & 67.51 & 88.42 & 86.71 & N/A & 12.79 \\
        \midrule
        Ours(960ms) & 75.78 & 97.08 & 89.07 & 91.76	& 7.41 \\
        +CTC-prefill & - & - & - & - & 6.45 \\
        ++Delay-Decision & \textbf{81.29} & 96.18 & \textbf{92.47} & 91.97 & \textbf{6.36} \\
        \midrule
        Ours(640ms) & 71.16 & 97.71 & 88.29 & 92.66 & 8.18 \\
        $\text{Ours}^*$(640ms) & 80.57 & 96.15 & 91.89 & \textbf{93.66} & 6.81 \\
        \midrule
        Ours(480ms) & 68.90 & 98.15 & 87.23 & 91.96 & 12.69 \\
        $\text{Ours}^*$(480ms) & 73.68 & 96.93 & 90.11 & 92.83 & 8.86 \\
        \midrule
        Ours(320ms) & 62.45 & \textbf{98.83} & 85.09 & 90.45 & 15.16 \\
        $\text{Ours}^*$(320ms) &70.09 & 97.61 & 88.48 & 92.15 & 9.00 \\
        \bottomrule
    \end{tabular}
    \end{adjustbox}
    \label{tab:streaming_turn}
\end{table}
The evaluation results are presented in Table~\ref{tab:streaming_turn}. To evaluate turn state prediction under long-form streaming audio, we construct a word-level benchmark. The dataset consists of two parts: (1) concatenated short audio segments, designed to improve coverage of rare states such as backchannel and wait; and (2) real long-form audio with turn state labels annotated at the text level.
Since variations in ASR outputs across different models can significantly affect word-level turn state evaluation, we adopt a teacher-forcing inference protocol to eliminate the impact of recognition errors. Specifically, at each decoding step, the ground-truth transcript is fed into the model, allowing us to isolate and evaluate turn state prediction performance under the assumption of perfect ASR.

For the CTC-prefill setting, the initial 2 seconds of audio are decoded using the CTC head, and the resulting transcript is used to initialize the LLM decoder. Subsequent tokens are then generated autoregressively by the LLM. This design is motivated by the observation that the LLM decoder tends to produce less reliable predictions in early streaming stages due to insufficient context. Therefore, the acoustic model is used to provide a strong initialization at the beginning, while the LLM gradually takes over as more context becomes available.

\vspace{-1.5em}
\begin{table}[h]
    \centering
    \caption{We evaluate the ASR performance in terms of CER on open-source Chinese benchmark datasets, with our model operating under a 960 ms chunk-based input setting. Stage-Turn refers to the streaming model obtained after training on streaming ASR and turn detection data.} 
    \begin{adjustbox}{width=0.5\textwidth}
    \begin{tabular}{l|c|c|c|c|c}
        \toprule
        Model & Fleurs-ZH & SpeechIO & WenetSpeech(net/meeting) & CV-ZH & AIShell2 \\
        \midrule
        \multicolumn{6}{c}{\textit{Offline Models}} \\
        Whisper-large-v3 & 4.09 & 7.56 & 9.86/19.11 & 12.91 & 5.06 \\
        Qwen3-ASR-0.6B & 2.88 & 3.44 & 5.97/6.88 & 6.89 & 3.15 \\
        Doubao-ASR & 2.69 & 2.93 & - & 5.95 & 2.85 \\
        Fun-ASR-nano & 2.56 & - & 6.01/6.60 & - & - \\ 
        FireRedASR-AED & - & - & 4.88/4.76 & - & - \\
        \midrule
        \multicolumn{6}{c}{\textit{Streaming Models}} \\
        Uni-ASR & 3.43 & - & 6.44/8.04 & - & - \\
        X2-Turn & 6.22 & 8.22 & 10.39/12.18 & 17.82 & 5.36 \\
        \midrule
        Ours(Stage1) & 3.25 & 3.31 & 6.29/5.97 & 6.46 & 2.92 \\
        Ours(Stage-Turn) & 5.35 & 5.52 & 8.52/9.42 & 9.82 & 4.96 \\
        +CTC-prefill & 5.01 & 4.72 & 8.21/8.98 & 8.92 & 4.05 \\
        \bottomrule
    \end{tabular}
    \end{adjustbox}
    \label{tab:streaming_asr}
\end{table}
\vspace{-2em}
\subsection{Evaluation on Streaming ASR}
In real-world scenarios, ASR performance significantly affects the accuracy of word-level turn state prediction; therefore, it is essential to evaluate the streaming ASR capability of the model. As shown in Table~\ref{tab:streaming_asr}, our model achieves slightly better offline ASR performance compared to the similarly sized Qwen3-ASR-0.6B. After joint training for streaming ASR and turn detection, the ASR performance shows a certain degree of degradation. However, this degradation can be effectively mitigated by applying the CTC-prefill decoding strategy described in Section~\ref{sec:streaming_turn_eval} during streaming inference.

\vspace{-1em}
\subsection{Latency Analysis}
The primary source of latency in the current system arises from the waiting time introduced by the chunk size. Under standard streaming settings, the latency for word-level turn state prediction is approximately 320 ms.
With the delayed decision strategy, the turn state at the current token cannot always be determined immediately. Empirically, we observe that the correct state can typically be resolved within at most two subsequent tokens. As a result, this strategy introduces an additional latency of approximately 160 ms.

%% file: sections/conclusion.tex
\vspace{-1em}
In this paper, we propose Gvoice-Turn, a unified model that jointly performs streaming ASR and turn detection, enabling simultaneous prediction of text tokens and turn state tokens. To evaluate performance under long-form streaming audio conditions, we construct a streaming turn detection benchmark, on which our model achieves competitive results compared with state-of-the-art approaches. Furthermore, we introduce a delayed decision strategy that revises historical state predictions, further improving turn state accuracy. 
In future work, we will focus on enabling more fine-grained streaming ASR and turn detection with shorter chunk sizes.
\newpage